%% file: main.tex
\documentclass[ALICE,manyauthors]{cernphprep}
\usepackage[comma,square,numbers,sort&compress]{natbib}

\usepackage{lineno}
\usepackage{xspace}
\usepackage{hyperref}
\usepackage[capitalise]{cleveref}
\usepackage[T1]{fontenc}
\usepackage{orcidlink}

\begin{document}
\input{commands.tex}

\begin{titlepage}
\PHyear{2026}       
\PHnumber{314}      
\PHdate{26 November}  

\title{Measurement of higher-order cumulants of the net-proton number in proton-proton collisions at \s = 13 TeV at the LHC}
\ShortTitle{Higher-order net-proton cumulants in pp collisions at \s = 13 TeV}   

\Collaboration{ALICE Collaboration\thanks{See Appendix~\ref{app:collab} for the list of collaboration members}}
\ShortAuthor{ALICE Collaboration} 

\begin{abstract}
In this Letter, the first measurement of normalized net-proton cumulants up to the sixth order in pp collisions at $\sqrt{s} = 13$ TeV at the LHC is reported. The measurements are presented as a function of the average charged-particle multiplicity at midrapidity. Since net-proton cumulants are sensitive to baryon-number conservation, the results are compared with canonical statistical hadronization calculations based on Thermal-FIST and benchmarked against PYTHIA predictions. The Thermal-FIST model parameters are constrained by the measured second-order cumulants. While Thermal-FIST provides a consistent description of the measurements of net-proton cumulants up to the sixth order, PYTHIA exhibits significant deviations. The observed positive normalized sixth-order cumulant, persisting up to the highest multiplicities, constrains the magnitude of any potentially measurable chiral critical behavior within the analyzed acceptance and current model assumptions.
\end{abstract}
\end{titlepage}

\setcounter{page}{2} 


\section{Introduction}

The properties of strongly interacting matter at finite temperature are described by lattice quantum chromodynamics (LQCD) calculations~\cite{Brown:1990ev, Ratti:2018ksb, Gross:2022hyw, Aarts:2023vsf}. In this approach, all relevant observables, extracted from the QCD grand-canonical partition function, are evaluated via Monte Carlo (MC) integration in a discretized euclidean space-time. In the regime of vanishing baryon-chemical potential, $\mu_B\sim0$, and for physical values of the light-flavor quark masses, LQCD calculations predict a smooth crossover evolution between a thermalized partonic phase and a hadronic one, around a pseudo-critical temperature $T_{\mathrm{pc}}\approx156\ \mathrm{MeV}$~\cite{Bazavov:2020bjn, Bollweg:2022fqq}. However, in the QCD chiral-symmetric limit, i.e., for vanishing light-flavor quark masses, a critical phase transition is expected to take place at a critical temperature $T_{\mathrm{c}}\approx143\ \mathrm{MeV}$~\cite{Ding:2024sux}. The critical behavior expected in the chiral limit, known as chiral criticality, belongs to the $O(4)$ universality class, the same as magnetization transitions in spin lattices. Residual effects of chiral criticality are predicted to be measurable also at the physical point, i.e., for physical quark masses, at $\mu_B=0$~\cite{Morita:2014fda}.

Among the observables used to characterize the finite-temperature QCD phase structure, the susceptibilities of conserved charges (electric charge, baryon number, and strangeness) are suited to explore critical effects due to their relation to correlation lengths~\cite{Stephanov:2008qz, Cheng:2008zh, Bazavov:2020bjn, Bollweg:2022fqq, Adam:2025phc}. The susceptibility of order $n$ for the charge $Q$, $\chi^Q_n$, is defined as the $n$-th order derivative of the reduced pressure ($P/T^4$) with respect to the reduced chemical potential of the same charge ($\mu_Q/T$). Ratios of susceptibilities, which are computed from theory, are related to the corresponding normalized cumulants of the conserved charge, $\kappa_{n}^{Q}$, which can be measured experimentally. The measurement of cumulants is based on counting particles carrying the conserved charge $Q$ emitted by the system created in high-energy hadronic collisions. The main focus of this Letter is the study of ratios of cumulants of the net-proton number, i.e., the difference between the number of protons and that of antiprotons. These observables, serving as proxies of corresponding cumulants of the net-baryon number, have long been proposed as probes of the QCD phase diagram, both at finite and vanishing $\mu_B$~\cite{Stephanov:2011pb, Bollweg:2022fqq, Adam:2025phc}. The vanishing $\mu_B$ conditions are obtained in the laboratory in TeV-energy-scale hadronic collisions: at midrapidity, the amount of antibaryons balances that of baryons~\cite{ALICE:2010hjm, ALICE:2023ulv}. Under such conditions, both hadron yields and second-order cumulants are consistent with expectations from the hadron resonance gas (HRG) model at $T_{\mathrm{pc}}$, including charge-conservation effects~\cite{ALICE:2022xpf,ALICE:2024rnr,Vovchenko:2019kes}. On the other hand, net-proton cumulants of order $n>3$ are expected to probe genuine QCD effects, which are reflected in downward deviations of the corresponding observables from ideal HRG model expectations~\cite{Bazavov:2020bjn, Adam:2025phc}. The magnitude of these deviations is expected to increase with the cumulant order. Moreover, it is expected that effects of residual criticality appear in the cumulants of order $n>4$. In particular, lattice QCD calculations predict the normalized sixth-order cumulant, $\kappa^B_6/\kappa^B_2$, to be negative at the pseudocritical temperature $T_{\mathrm{pc}}$, with a value of approximately $\kappa^B_6/\kappa^B_2\approx-0.27$~\cite{Morita:2014fda, Bollweg:2022fqq}. The experimental observation of a negative normalized sixth-order cumulant could indicate the presence of chiral criticality, provided that detector acceptance and additional correlations driven by charge-conservation effects do not alter the sign of the cumulant. Additionally, a scan of higher-order cumulants as a function of the system size, experimentally characterized by the charged-particle multiplicity, supplies complementary information on a possible onset of such effects, provided that the evolving acceptance of the differential measurement, e.g., due to the $\langle p_{\mathrm{T}}\rangle$ shift from low to high multiplicity, is taken into account.

Overall, heavy-ion collisions provide the most promising environment for the formation of thermalized partonic matter, owing to their large system size and the high energy density deposited in the interaction region. Nevertheless, several measurements at the Large Hadron Collider (LHC) have revealed that small collision systems, such as proton-proton (pp) collisions, exhibit features that are remarkably similar to those observed in larger systems. These include the observation of a smooth increase in the ratio between the yields of strange and non-strange hadrons~\cite{ALICE:2016fzo}, as well as the existence of multi-particle momentum correlations that closely resemble the transverse-momentum anisotropy effects observed in heavy-ion collisions, which are attributed to partonic flow and quark coalescence~\cite{STAR:2001ksn, PHENIX:2006dpn, ALICE:2014wao}. Moreover, long-range two-particle correlations have also been observed in pp collisions at the LHC~\cite{CMS:2010ifv, ATLAS:2015hzw, Grosse-Oetringhaus:2024bwr, ALICE:2025bwp}. Such observations motivate a direct search for chiral criticality also in pp collisions via higher-order net-proton cumulants. This is particularly relevant for pp interactions where a high multiplicity of charged particles is observed, as they bridge the gap between small and large systems. A first study in this direction was carried out by the STAR Collaboration at the Relativistic Heavy Ion Collider (RHIC) in Brookhaven~\cite{STAR:2023zhl}. In pp collisions at $\sqrt{s}=200\ \mathrm{GeV}$, corresponding to $\mu_B\approx25\ \mathrm{MeV}$~\cite{Andronic:2005yp}, the normalized sixth-order net-baryon cumulant exhibits a monotonic decrease with increasing multiplicity. In the highest multiplicity interval, the measured value is $\kappa_{6}(\mathrm{p} - \mathrm{\bar{p}})/\kappa_{2}(\mathrm{p} - \mathrm{\bar{p}})=-0.18\pm0.10(\mathrm{stat.})\pm1.2
(\mathrm{syst.})$~\cite{STAR:2023zhl}. However, such results are affected by large statistical and systematic uncertainties, preventing definitive conclusions on the sign of this normalized cumulant. The LHC provides ideal conditions to improve on this initial measurement, using the larger collected luminosities and higher collision energy, enabling the possibility to characterize more precisely net-proton number fluctuations in high-multiplicity pp events.

\section{The ALICE detector and data analysis}

The results presented in this Letter are extracted from a data sample of pp collisions at a center-of-mass energy of \s = 13 TeV collected between 2017 and 2018 by the ALICE Collaboration. The ALICE detector and its performance are described in detail in Refs.~\cite{ALICE:2008ngc, ALICE:2014sbx}. The events were selected using a minimum bias (MB) trigger condition defined as the coincidence of signals in the V0A and V0C scintillator arrays~\cite{ALICE:2013axi} situated on both sides of the nominal collision point, covering the pseudorapidity ($\eta$) intervals $2.8<\eta<5.1$ and $-3.7<\eta<-1.7$, respectively. On top of the MB baseline, the acquisition of high-multiplicity (HM) events was triggered requiring that the amplitude of the signal recorded by the V0 system, which is correlated to the multiplicity of charged particles produced in the collisions, exceeded a threshold tuned to enable the triggered acquisition of the 0.1\% highest-multiplicity events. Moreover, only inelastic events where at least one charged particle is produced in the acceptance $\vert\eta\vert<1$ (INEL$>$0) were selected. Furthermore, it was required that the reconstructed primary-vertex (PV) position along the beam direction ($z$-axis) is consistent with the nominal interaction point within $\pm$10 cm. Additional selections were also applied to reject pile-up events, consisting of overlapping collisions occurring either in the same or in a different bunch crossing~\cite{Arslandok:2022dyb}. Using these criteria, about $1.5\times10^9$ MB and $5\times10^8$ HM events were selected: this event sample is subdivided into multiplicity classes defined as percentiles of the distribution of the V0 signal amplitude~\cite{ALICE:2020swj}, namely, 0--0.1\%, 0--10\%, 10--20\%, 20--30\%, 30--40\%, 40--50\%, 50--70\%, and 70--100\%. The average charged-particle multiplicity in each of these classes was measured and presented in Ref.~\cite{ALICE:2020swj}.

The tracks of charged particles produced at midrapidity were reconstructed using the space points measured by the central-barrel tracking detectors of ALICE, namely, the Inner Tracking System (ITS)~\cite{ALICE:2010tia} and the Time Projection Chamber (TPC)~\cite{Alme:2010ke}, both covering the full azimuthal angle. In the present measurement, the pseudorapidity acceptance utilized at midrapidity is $\vert\eta\vert<0.8$, ensuring optimal tracking and particle-identification (PID) performance. A sample of tracks with a good quality of the kinematic fit was obtained by applying rectangular selections to track properties, such as the number of space points used in the track fit and the $\chi^2$ of the fit normalized by the number of space points. In addition, tight selections were applied to the distance of closest approach (DCA) of the extrapolated tracks to the primary vertex, measured separately along the $z$-axis and in the transverse plane. Namely, it was required that $\vert\mathrm{DCA}_z\vert<1\ \mathrm{cm}$, while a $7\sigma$ selection was applied to $\mathrm{DCA}_{xy}$, where $\sigma$ is the $p_{\mathrm{T}}$-dependent $\mathrm{DCA}_{xy}$ resolution. This threshold corresponds to about $0.09\ \mathrm{cm}$ and $0.03\ \mathrm{cm}$ for tracks with $p_{\mathrm{T}}=0.5\ \mathrm{GeV}/c$ and $p_{\mathrm{T}}=1.5\ \mathrm{GeV}/c$, respectively. In this way, the contamination from knock-out interactions in the detector material, as well as from weak decays of (anti)hyperons, i.e., (anti)baryons composed of light valence (anti)quarks and at least one (anti)strange valence (anti)quark, was reduced to about 5\% in the acceptance of the present measurement, as estimated with MC simulations.

(Anti)protons were identified on a track-by-track basis using the PID information provided by the ITS, TPC, and Time-of-Flight (TOF) detector~\cite{Akindinov2013}. The $p_{\mathrm{T}}$ acceptance of the measurement was set to $0.5<p_{\mathrm{T}}<1.5\ \mathrm{GeV}/c$, where the bulk of the proton production was measured and the (anti)proton PID purity exceeded 98\% on average. The purity was estimated in a data-driven way by fitting signal and background components in the distributions of the PID variables described below, similarly to previous studies of identified hadrons at midrapidity~\cite{ALICE:2020nkc}. The purity was then defined as the ratio between the number of (anti)proton candidates, computed as the integral of the signal distribution, and the total number of selected tracks. Concerning the PID observables, the specific energy loss $\mathrm{d}E/\mathrm{d}x$ measured both in the four outermost ITS layers and in the TPC gas volume was compared with the Bethe-Bloch formula calculation for the proton mass hypothesis at the same momentum of the analyzed track. The difference between the observed and expected values was then normalized by the experimental $\mathrm{d}E/\mathrm{d}x$ resolution, $\sigma$: the resulting quantity, indicated as $n\sigma$, was required to be $\vert n\sigma_{\mathrm{ITS}}\vert<3$ and $\vert n\sigma_{\mathrm{TPC}}\vert<3$. In addition, for tracks with $p_{\mathrm{T}}>1\ \mathrm{GeV}/c$, an analogous variable was defined with the time elapsed between the collision time and the arrival of tracks at the TOF detector. The corresponding selection is $\vert n\sigma_{\mathrm{TOF}}\vert<3$. For $p_{\mathrm{T}}>1\ \mathrm{GeV}/c$, both the TPC and TOF were used to identify (anti)protons.

The normalized cumulants computed from the analyzed data sample are affected by the efficiency of the track reconstruction and selection criteria. To estimate this effect, an MC simulation was performed employing the PYTHIA 8 event generator~\cite{Bierlich:2022pfr}, with the Monash tune~\cite{Skands:2014pea}, and the GEANT 4 transport code~\cite{GEANT4:2002zbu}, relying on an accurate model of the ALICE detector layout. The efficiency was computed from the simulated sample as the fraction of generated protons passing the same reconstruction and selection criteria applied in the data. The estimated efficiency is about 75\% and 45\% for protons in the ranges $0.5<p_{\mathrm{T}}<1.0\ \mathrm{GeV}/c$ and  $1.0<p_{\mathrm{T}}<1.5\ \mathrm{GeV}/c$, respectively, with $p_{\mathrm{T}}$-dependent values in both sub-intervals~\cite{ALICE:2020nkc}. The efficiency in the range $1.0<p_{\mathrm{T}}<1.5\ \mathrm{GeV}/c$ is dominated by the efficiency to match tracks to TOF space points, which is also affected by the (anti)proton absorption in the material between the TPC and TOF. For antiprotons, the efficiency values are lower by about 10\% due to the larger absorption cross sections in the detector materials~\cite{ALICE:2013yba, ALICE:2023ulv}. The efficiency-corrected cumulants were then obtained using analytical formulae derived in a previous work under the assumption of a binomial detector response~\cite{Nonaka:2017kko}. This procedure, including the binomial hypothesis, was validated in the analysis through an MC closure test, where the full analysis chain was applied to simulated data to check for potential biases. Using a sample of about 70M simulated collisions, the reconstructed cumulants up to the sixth order are compatible with the generated ones within statistical uncertainties over the full 0--100\% multiplicity range.

The obtained normalized fourth- and sixth-order cumulants are contaminated by the background global multiplicity fluctuations present in the finite multiplicity classes analyzed. These effects, also known as volume fluctuations (VF)~\cite{Braun-Munzinger:2016yjz}, were estimated using an event-mixing procedure~\cite{Rustamov:2022sqm, Holzmann:2024wyd, Arslandok:2025ntq}. In this approach, tracks are randomly selected from uncorrelated events to construct mixed events (ME) with the same track multiplicity as the original event, thereby preserving the original VF effect. At the same time, any correlations existing within the same event are removed by the mixing. The events used for the track sampling are required to have the same charged-track multiplicity as the original event, as well as a $z$-coordinate of the reconstructed interaction point within 2.5 cm of the original event. The impact of correlated sources, such as resonance decays into charged particles, e.g., $\rho\to\pi^+\pi^-$, was suppressed by performing the mixing using only same-sign tracks: specifically, only negatively charged tracks in the same acceptance of the antiproton measurement were considered. Using this requirement, double-counting effects in the initial charged-particle multiplicity, arising from opposite-charge particle pairs produced in resonance decays and leading to a bias in the VF estimation~\cite{Holzmann:2024wyd}, were reduced. Finally, the cumulants of the volume distributions ($\kappa_{n}(V)$) were extracted from measurements of antiproton cumulants ($\kappa_{n}(\mathrm{\bar{p}})$) in the ME sample up to the third order using the relations derived in Ref.~\cite{Braun-Munzinger:2016yjz}:

\begin{linenomath}
\begin{equation}\label{eq:k2vol}
\dfrac{\kappa_{2}(V)}{\langle V\rangle^{2}}=\left[\dfrac{\kappa_{2}(\bar{\mathrm{p}})}{\langle \bar{\mathrm{p}}\rangle^{2}}-\dfrac{1}{\langle \bar{\mathrm{p}}\rangle}\right]_{\mathrm{ME}},
\end{equation}
\begin{equation}\label{eq:k3vol}
\dfrac{\kappa_{3}(V)}{\langle V\rangle^{3}}=\left[\dfrac{\kappa_{3}(\bar{\mathrm{p}})}{\langle \bar{\mathrm{p}}\rangle^{3}}-3\dfrac{\kappa_{2}(\bar{\mathrm{p}})}{\langle \bar{\mathrm{p}} \rangle^{3}} + \dfrac{2}{\langle \bar{\mathrm{p}}\rangle^{2}}\right]_{\mathrm{ME}}.
\end{equation}
\end{linenomath}

The VF-corrected cumulants were computed analytically under the uncorrelated-source hypothesis. In the normalized fourth- and sixth-order cumulants, the volume cumulants up to the second- and third-order were required, respectively:

\begin{linenomath}
\begin{equation}\label{eq:k4corr}
\left[\dfrac{{\kappa}_{4}(\mathrm{p - \bar{p}})}{{\kappa}_{2}(\mathrm{p - \bar{p}})}\right]_{\mathrm{corr.}}=\dfrac{{\kappa}_{4}(\mathrm{p - \bar{p}})}{{\kappa}_{2}(\mathrm{p - \bar{p}})}-3{\kappa}_{2}(\mathrm{p - \bar{p}})\dfrac{\kappa_{2}(V)}{\langle V\rangle^{2}},
\end{equation}
\begin{equation}\label{eq:k6corr}
\left[\dfrac{{\kappa}_{6}(\mathrm{p - \bar{p}})}{{\kappa}_{2}(\mathrm{p - \bar{p}})}\right]_{\mathrm{corr.}}=\dfrac{{\kappa}_{6}(\mathrm{p - \bar{p}})}{{\kappa}_{2}(\mathrm{p - \bar{p}})}-15\left[{\kappa}_{4}(\mathrm{p - \bar{p}})\right]_{\mathrm{corr.}}\dfrac{\kappa_{2}(V)}{\langle V\rangle^{2}}-15{\kappa}_{2}^{2}(\mathrm{p - \bar{p}})\dfrac{\kappa_{3}(V)}{\langle V\rangle^{3}}.
\end{equation}
\end{linenomath}

On the contrary, VF effects are suppressed in the second-order net-proton cumulants at the LHC energies due to the symmetry between the matter and antimatter produced at midrapidity~\cite{Braun-Munzinger:2016yjz, ALICE:2022xpf, ALICE:2024rnr}.

The statistical uncertainties in the measured observables were estimated with a subsampling technique~\cite{Anticic:2013htn, Pandav:2018bdx}, subdividing the initial data sample into 20 subsamples of equal size and computing the statistical uncertainty as the standard deviation of the average of the results in each of the subsamples. In addition, various sources of systematic uncertainty were taken into account. First, the full analysis chain was repeated with different configurations of the main event and track selections. Specifically, random variations were simultaneously applied to the $\chi^2$ of the kinematic fit, number of space points in TPC, DCA both along $z$ and in the transverse plane, PID variables, and $z$-coordinate of the reconstructed collision. The systematic uncertainty related to these sources was estimated as the standard deviation of the results obtained in all of the trials. In this way, the correlations among separate selection variations are directly taken into account. The uncertainties in the normalized second-order, fourth-order, and sixth-order cumulants are about $5\times10^{-4}$, $1\times10^{-3}$, $5\times10^{-3}$, respectively. The dominant contribution to the multi-trial uncertainty originates from DCA variations, while PID uncertainties contribute about half of the total multi-trial uncertainty. As an additional systematic source, the effect of using same-sign tracks in the VF estimation was studied by carrying out the event mixing using positive tracks and estimating the volume cumulants from the mixed-event protons. The resulting uncertainties are about 0.01 and 0.05 in absolute value in the normalized fourth- and sixth-order cumulants, respectively. The effect of the same-sign sample selection represents the leading contribution to the total systematic uncertainties for the fully-corrected higher-order cumulants in the present analysis. Finally, the consistency across the different data-taking years was assessed by comparing the fully-corrected results obtained separately in the 2017 and 2018 samples. A difference of about $2\times10^{-3}$ is observed in the normalized second-order cumulant, while the effect in the higher-order cumulants is negligible within statistical uncertainties. The different systematic contributions, considered as uncorrelated with each other, were added in quadrature in the final results. The resulting total systematic uncertainties are considered as fully correlated with multiplicity, since the dominant systematic sources are multiplicity-correlated.

\section{Results}

\begin{figure}[htb]
    \begin{center}
    \includegraphics[width = 0.5\textwidth]{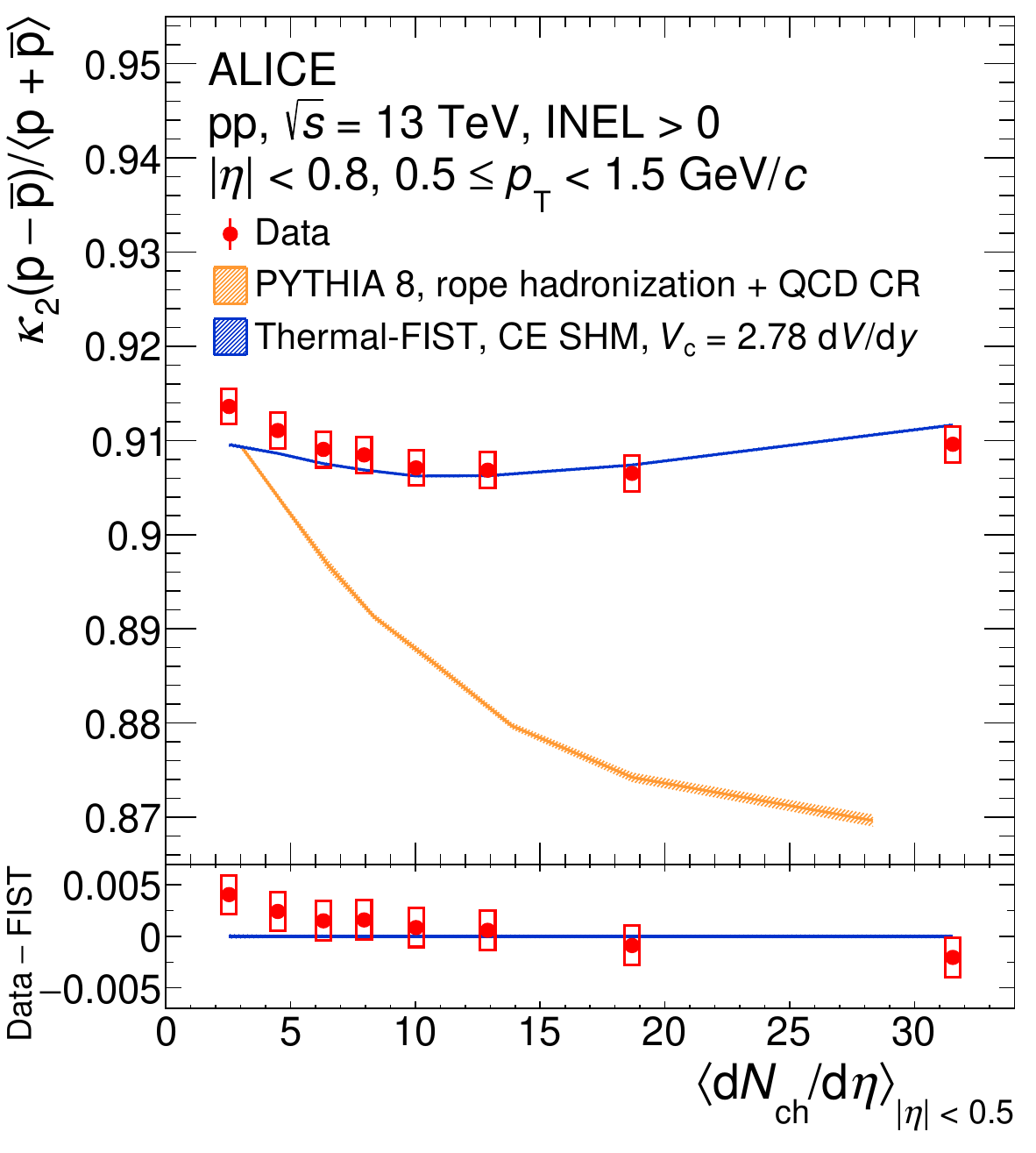}
    \end{center}
    \caption{Normalized second-order cumulant of the net-proton number as a function of the average charged-particle multiplicity at midrapidity, \avdndeta, measured in $\vert\eta\vert<0.5$. The highest-multiplicity point was obtained from the HM-triggered sample, while all others were extracted from the MB sample. Boxes depict systematic uncertainties, while statistical uncertainties are smaller than the markers. The data is compared with calculations from PYTHIA 8 and Thermal-FIST, using a canonical ensemble statistical hadronization model (CE SHM) with a canonical volume $V_{c} = 2.78\ \mathrm{d}V/\mathrm{d}y$. More details on the Thermal-FIST parameters are provided in the main text. The lower panel shows the difference between the data and the Thermal-FIST calculations.}
    \label{fig:k2k2sk}
\end{figure}

The normalized second-order cumulant of the net-proton number is shown in \cref{fig:k2k2sk} as a function of the average charged-particle multiplicity at midrapidity, \avdndeta, measured in $\vert\eta\vert<0.5$ for each of the classes defined through the measured amplitudes in the V0 detector~\cite{ALICE:2020swj}. The highest-multiplicity point is obtained from the HM-triggered data sample, while all others are extracted from the MB sample. Overall, the normalized second-order cumulant reaches values close to 0.91 across the analyzed multiplicity range, hence deviating from the uncorrelated particle-production baseline, which at the LHC is equal to unity for all even-order normalized cumulants. It is also observed that this normalized cumulant has only a mild dependence on \avdndeta, with an increase of about $5\times10^{-3}$ from high to low multiplicity events. Moreover, a slight increase of less than $2\times10^{-3}$ is observed moving from the 10\% to the 0.1\% highest-multiplicity events. These effects are interpreted as a result of the change in the effective acceptance of (anti)protons in the $p_{\mathrm{T}}$ range used, since, at first approximation, the second-order cumulant is linearly affected by the measurement acceptance~\cite{Braun-Munzinger:2016yjz, Vovchenko:2020kwg}. The acceptance modification is caused by the evolution of the $p_{\mathrm{T}}$ distribution of (anti)protons as a function of \avdndeta. This effect was checked by integrating Blast-Wave parameterizations of (anti)proton spectra tuned to the $p_{\mathrm{T}}$ spectra measured by the ALICE Collaboration~\cite{ALICE:2020nkc} in the integration range $0.5 < p_{\mathrm{T}}<1.5\ \mathrm{GeV}/c$ and comparing the result with the full integral of the $p_{\mathrm{T}}$ distribution. The evolution observed across multiplicity qualitatively reproduces the dependence on \avdndeta observed for the normalized second-order cumulant. Similar effects have been observed also in previous studies performed by the ALICE Collaboration in Pb--Pb collisions~\cite{ALICE:2022xpf, ALICE:2024rnr}.

The experimental results cannot be compared directly to LQCD calculations, which describe an infinite system where the fundamental degrees of freedom are quarks and gluons. In fact, the experimental results are compared with models based on different descriptions of hadronization. By including experimental effects such as the finite detector acceptance, these models constitute non-critical baselines for the data, providing information about residual effects ascribable to thermalized QCD. In this Letter, color-string fragmentation and statistical hadronization are considered. The former is implemented in the PYTHIA 8 event generator~\cite{Bierlich:2022pfr}. These calculations include the rope hadronization mechanism~\cite{Christiansen:2015yqa}, responsible for the enhancement of the production of strange particles, and the QCD-based color-reconnection model, reproducing the observed baryon-to-meson ratios via the formation of baryon-junction topologies~\cite{Bierlich:2014xba}. On the other hand, the Thermal-FIST code~\cite{Vovchenko:2019pjl} was used to perform calculations in the statistical hadronization framework. Specifically, the canonical ensemble (CE) implementation of the statistical model was used, since it includes the effect of exact baryon-number conservation. In Thermal-FIST, this is achieved by carrying out the calculations within a midrapidity-centered truncated fireball, whose size is determined by a parameter labeled as canonical volume, $V_{\mathrm{c}}$, which is tuned on the data~\cite{Vovchenko:2019kes}. Thermal-FIST also relies on thermodynamic parameters, such as the chemical freeze-out temperature, $T_{\mathrm{chem}}$, the volume corresponding to one unit of rapidity, $\mathrm{d}V/\mathrm{d}y$, and the strangeness-saturation parameter, $\gamma_s$, accounting for incomplete strangeness thermalization. These parameters were determined in previous works by fitting the average yields of hadrons measured by the ALICE Collaboration across different collision systems~\cite{Vovchenko:2019kes}. The effect of strong and electromagnetic resonance decays was also included in the model calculations. Finally, the (anti)proton $p_{\mathrm{T}}$ distributions were described by Blast-Wave functions. The Blast-Wave parameters were extracted by fitting the $\pi^{\pm}$, K$^{\pm}$, and (anti)proton $p_{\mathrm{T}}$ spectra measured by the ALICE Collaboration in pp collisions at $\sqrt{s}=13$ TeV, in a low-$p_{\mathrm{T}}$ interval~\cite{ALICE:2022xpf, ALICE:2020nkc}.

In \cref{fig:k2k2sk}, it is observed that both the PYTHIA and Thermal-FIST predictions deviate from unity. The mild multiplicity dependence of the data is reproduced by Thermal-FIST, while the PYTHIA calculations show a monotonic decrease from low- to high-multiplicity events, where the largest deviation from data is observed. This is possibly hinting an incomplete description of baryon-baryon and baryon-antibaryon correlations. On the other hand, the two models provide similar predictions for the lowest-multiplicity events. In Thermal-FIST, the $V_{\mathrm{c}}$ value that best describes the data is $V_{\mathrm{c}}=2.78\ \mathrm{d}V/\mathrm{d}y$. This result hints to the presence of a long-range rapidity correlation for baryon number in pp collisions at the LHC. Similar conclusions have been obtained by the analysis of (multi)strange-hadron fluctuations in pp collisions at $\sqrt{s}=5.02\ \mathrm{TeV}$~\cite{ALICE:2024rnr}. Incidentally, the $V_{\mathrm{c}}$ determined in the present work is slightly smaller than the value reproducing the second-order cumulants of both net-proton number and (multi)strange hadron numbers in Pb--Pb collisions at $\sqrt{s_\mathrm{NN}}=5.02$ TeV~\cite{ALICE:2024rnr}. This suggests that baryon-number conservation acts in a more local range in smaller collision systems.

\begin{figure}[htb]
    \centering
    \begin{tabular}{cc}
        \includegraphics[width=0.47\textwidth]{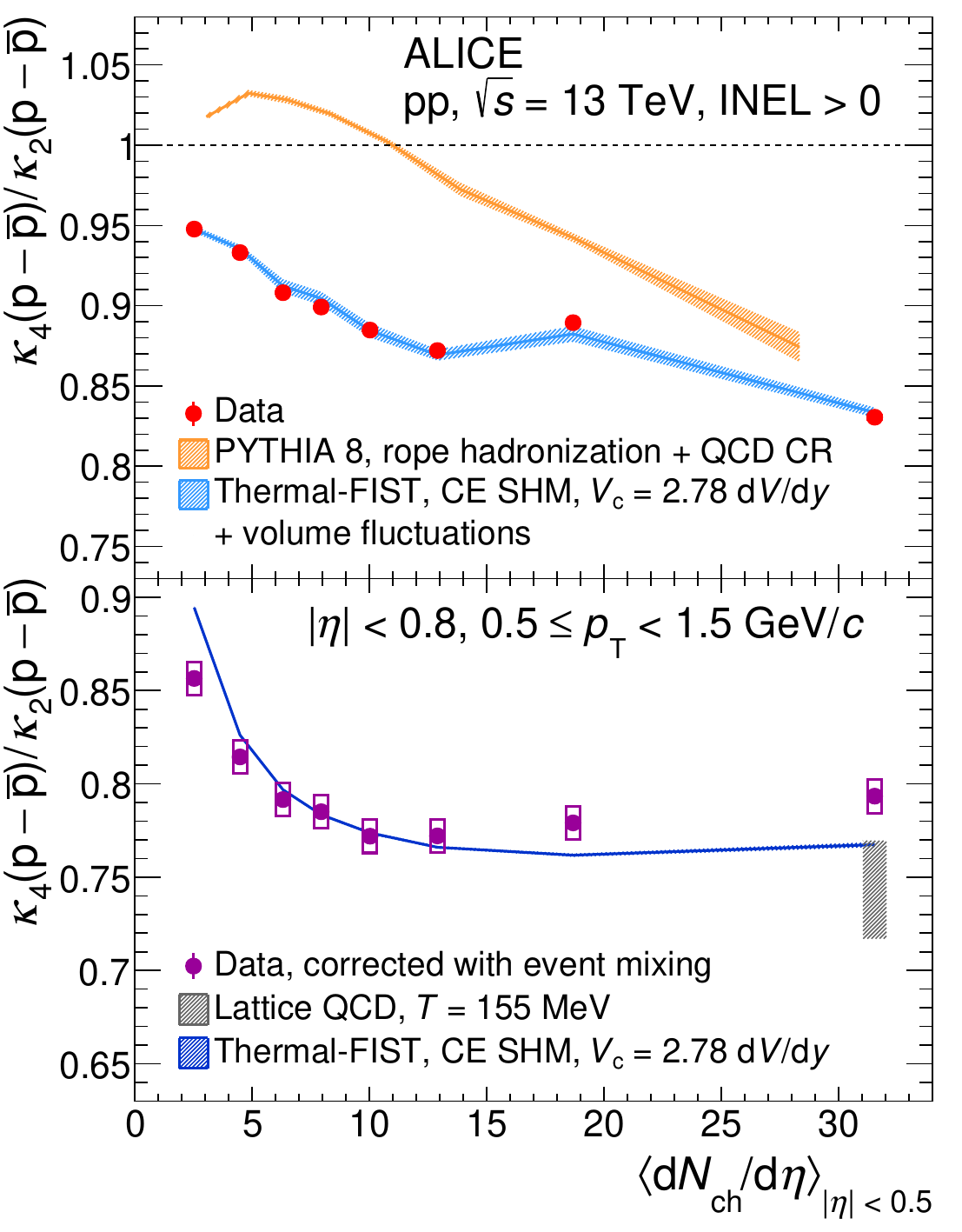} &
        \includegraphics[width=0.47\textwidth]{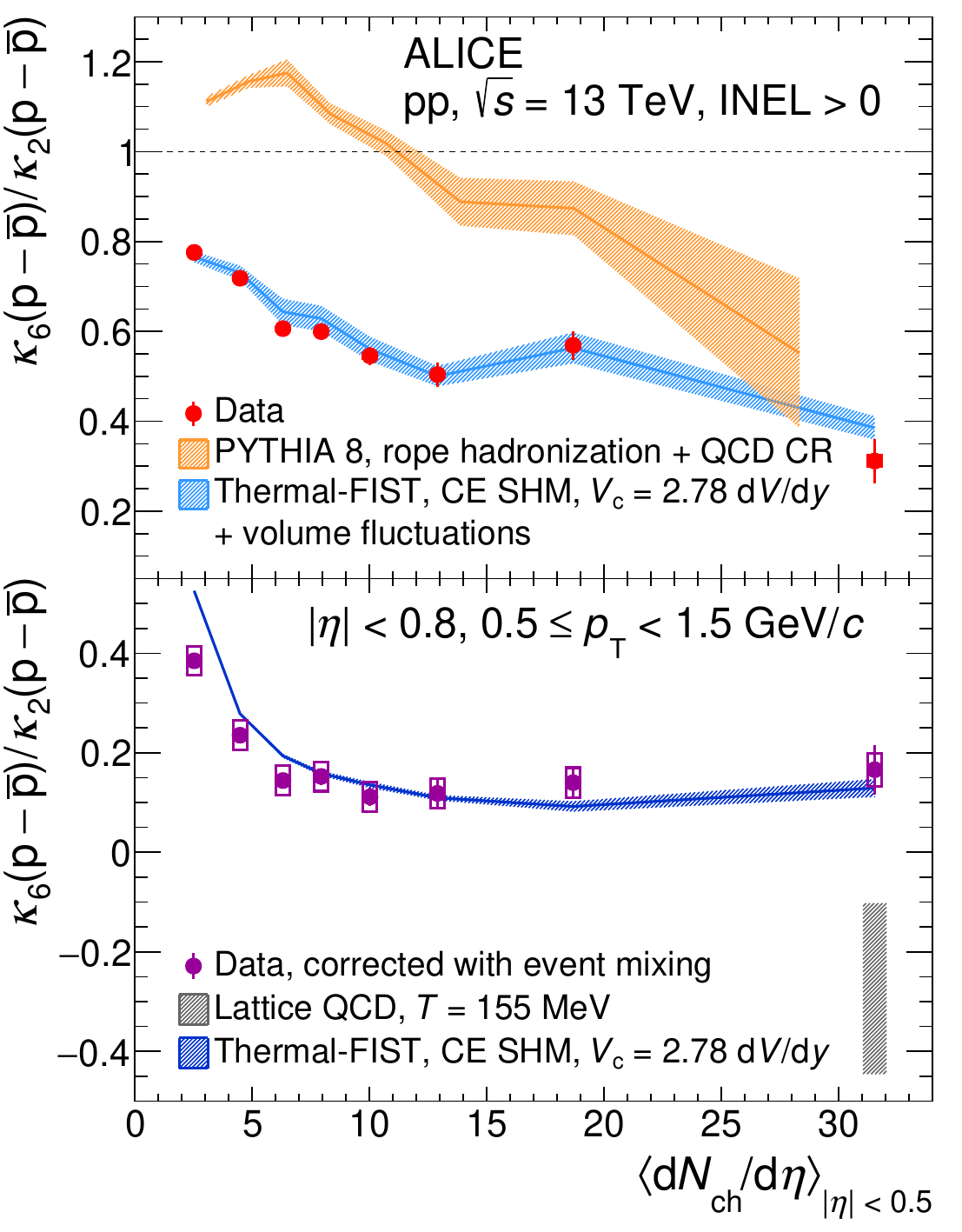} \\
        (a) & (b)
    \end{tabular}
    \caption{Normalized fourth- (a) and sixth-order (b) cumulants of the net-proton number as a function of the average charged-particle multiplicity at midrapidity, \avdndeta, measured in $\vert\eta\vert<0.5$. The highest-multiplicity points were obtained from the HM-triggered sample, while all others were extracted from the MB sample. The data are reported both as uncorrected (upper panels) and corrected (lower panels) for volume fluctuations using the event-mixing technique described in the main text. Statistical and systematic uncertainties are shown as bars and boxes, respectively. The uncorrelated particle-production baseline is shown as a black dashed line. The data are compared with calculations from PYTHIA 8, Thermal-FIST canonical ensemble statistical hadronization model (CE SHM) with a canonical volume $V_{c} = 2.78\ \mathrm{d}V/\mathrm{d}y$, and LQCD. Thermal-FIST calculations are reported both at fixed volume and analytically including volume fluctuations. More details about Thermal-FIST parameters are reported in the main text.}

    \label{fig:k4k2_and_k6k2}
\end{figure}

In \cref{fig:k4k2_and_k6k2}, the normalized fourth- and sixth-order cumulants of the net-proton number are shown, both as a function of \avdndeta. For both observables, the data points are reported both as corrected and uncorrected for VF effects. For the former, the aforementioned event-mixing technique was used. Both sets of results include efficiency corrections. Overall, the results show a deviation with respect to the uncorrelated baseline, both for the VF-corrected and uncorrected data. The VF-corrected data points show an additional suppression compared to the uncorrected ones. Both the fourth- and sixth-order VF-uncorrected ratios exhibit an overall decreasing trend for increasing \avdndeta, with a common non-monotonic pattern around \avdndeta$\simeq18$. This feature is suppressed after applying the event-mixing correction, suggesting that the previously-observed non-monotonic behavior is related to increasing VF in the highest-multiplicity interval obtained in the MB sample. The resulting VF-corrected data show a decreasing trend from low- to high multiplicity events, almost reaching a plateau for \avdndeta$\approx10$. The data at \avdndeta$>15$ hint at a slight increase going towards the highest-multiplicity events. Similarly for the lower-order fluctuations, these results can be interpreted as the evolving phase-space distribution of the produced (anti)protons as a function of multiplicity. Besides the uncorrelated particle-production baseline, the VF-corrected normalized sixth-order cumulant is also compared with zero to test the negative LQCD expectation for net-baryons in the presence of residual chiral criticality~\cite{Morita:2014fda, Bazavov:2020bjn}. In the current measurement, positive values are observed across the full multiplicity range analyzed. Specifically, for the highest-multiplicity points of both the MB and HM samples, the ratios show an upward deviation from zero by 3.2$\sigma$ and $2.8\sigma$, respectively. These results are in agreement within uncertainties with the results obtained by the STAR Collaboration in pp collisions at $\sqrt{s}=200\ \mathrm{GeV}$~\cite{STAR:2023zhl}. The results of the present analysis, which rely on the improved treatment of VF, pose tight constraints on the possible existence of measurable residual critical effects in the system created in high-multiplicity pp events at the LHC, within the acceptance of the present measurement.

Similarly to the normalized second-order cumulant, the higher-order fluctuation observables are also compared with PYTHIA 8 and Thermal-FIST calculations. In this context, PYTHIA calculations inherently include VF effects, as the total charged-particle multiplicity fluctuates on an event-by-event basis in the analyzed multiplicity intervals. On the contrary, Thermal-FIST calculations were by default carried out for fixed-volume conditions. To introduce VF in the model, the second- and third-order normalized cumulants of the antiproton number were extracted from the data. In contrast to their net-proton counterparts, these observables are affected by VF. The antiproton cumulants were then compared with fixed-volume calculations from Thermal-FIST. Using the relation between VF and particle cumulants, derived within the independent-source model as in Eqs.~\ref{eq:k2vol},~\ref{eq:k3vol},~\ref{eq:k4corr}, and~\ref{eq:k6corr}, VF corrections were calculated for the model predictions following the procedure described in previous phenomenological studies~\cite{Skokov:2012ds, Vovchenko:2020kwg}. These correction terms also include uncertainties propagated from the measured antiproton cumulants, which are reported in Appendix~\ref{appendix:supp_mat}. While PYTHIA calculations show larger values than the VF-uncorrected data, the Thermal-FIST calculations including VF effects are in agreement with the data shown in the upper panels of \cref{fig:k4k2_and_k6k2}. The latter model also provides a quantitative description of the aforementioned non-monotonic trend, supporting the hypothesis of a VF-related effect. In addition, the fixed-volume Thermal-FIST calculations allow to closely reproduce the VF-corrected normalized cumulants, except for the very-low multiplicity events. This effect could be related to the suboptimal description of $p_{\mathrm{T}}$ spectra by the Blast-Wave model in low multiplicity pp collisions~\cite{ALICE:2018pal, ALICE:2020nkc}. In addition, a hint of deviation between the model and data is also observed in the fourth-order ratio in the highest-multiplicity range, while the larger statistical uncertainties prevent precise conclusions in the sixth-order cumulant. Such discrepancies might arise from the approximated treatment of local baryon-number conservation in the utilized model. Overall, the level of agreement between Thermal-FIST and the data, both corrected and uncorrected, shows that it is possible to reproduce the measurements without invoking chiral criticality effects, as the underlying equation of state of the model is that of an ideal hadron-resonance gas, which does not include any critical behaviors nor interactions among the hadrons. Specifically, hadron-hadron repulsion effects are not included in the present calculations. The remaining differences between the VF-corrected and the Thermal-FIST calculations might also hint to an evolution of the baryon-number conservation range across the analyzed multiplicity interval.
For the sake of completeness, the normalized cumulants expected by LQCD for the net-baryon number are also reported in \cref{fig:k4k2_and_k6k2}~\cite{Bazavov:2020bjn}. However, it should be noted that a direct comparison between data and LQCD predictions is presently incomplete, as the theory calculations must take into account only the fraction of baryon number carried by protons in the measurement acceptance, as well as the effect of local baryon-number correlations~\cite{Braun-Munzinger:2016yjz, Vovchenko:2020kwg, Vovchenko:2021yen, Braun-Munzinger:2023gsd, Vovchenko:2024pvk}.

\section{Summary and Outlook}

In this Letter, the first measurement of normalized higher-order cumulants of the net-proton number in pp collisions at the top energy of the LHC during the Run 2 is presented. The obtained results suggest the presence of long-range rapidity correlations for baryon number, connecting the light-flavor hadronization in small and large systems: in both cases, the data are resembled by Thermal-FIST calculations relying on similar $V_c$ values, using a truncated fireball approach. In addition, the observation of positive normalized sixth-order cumulants in high-multiplicity pp events constrains possible observable effects of residual chiral criticality in small systems given the present detector acceptance. These studies will be further extended leveraging the large data samples collected during the LHC Run~3. Due to the large integrated luminosity, it will be possible to investigate higher-order net-proton cumulants beyond the sixth order, where chiral criticality effects are expected to be even more pronounced~\cite{Bollweg:2022fqq, Adam:2025phc}. In addition, more differential studies will be performed, classifying the topology of the reconstructed events, e.g., factoring out the contribution of events containing collimated particle jets. Moreover, the ultimate goal is to explore the QCD crossover with event-by-event fluctuations in heavy-ion collisions. Finally, it should be noted that the baryon-number acceptance of the present ALICE measurement could be limiting the sensitivity to possible critical effects, calling for future measurements over an extended experimental acceptance~\cite{Vovchenko:2020kwg}. All these studies will be fully enabled by the data samples collected by the ALICE Collaboration during the LHC Run~3 and Run~4, as well as by the ALICE~3 detector during the LHC Run 5 in the 2030s~\cite{ALICE:2022wwr}.

\newenvironment{acknowledgement}{\relax}{\relax}
\begin{acknowledgement}
\section*{Acknowledgements}
\input{fa_2026-11-17_Opt_C.tex}
\end{acknowledgement}

\bibliographystyle{utphys} 
\bibliography{bibliography}

\newpage
\appendix

\input{appendix} 

\section{The ALICE Collaboration}
\label{app:collab}
\input{Alice_Authorlist_2026-11-17_Opt_C.tex}  
\end{document}

%% file: commands.tex
%

\newcommand{\pp}           {pp\xspace}
\newcommand{\ppbar}        {\mbox{$\mathrm {p\overline{p}}$}\xspace}
\newcommand{\XeXe}         {\mbox{Xe--Xe}\xspace}
\newcommand{\PbPb}         {\mbox{Pb--Pb}\xspace}
\newcommand{\pA}           {\mbox{pA}\xspace}
\newcommand{\pPb}          {\mbox{p--Pb}\xspace}
\newcommand{\AuAu}         {\mbox{Au--Au}\xspace}
\newcommand{\dAu}          {\mbox{d--Au}\xspace}

\newcommand{\s}            {\ensuremath{\sqrt{s}}\xspace}
\newcommand{\snn}          {\ensuremath{\sqrt{s_{\mathrm{NN}}}}\xspace}
\newcommand{\pt}           {\ensuremath{p_{\rm T}}\xspace}
\newcommand{\meanpt}       {$\langle p_{\mathrm{T}}\rangle$\xspace}
\newcommand{\ycms}         {\ensuremath{y_{\rm CMS}}\xspace}
\newcommand{\ylab}         {\ensuremath{y_{\rm lab}}\xspace}
\newcommand{\etarange}[1]  {\mbox{$\left | \eta \right |~<~#1$}}
\newcommand{\yrange}[1]    {\mbox{$\left | y \right |~<~#1$}}
\newcommand{\dndy}         {\ensuremath{\mathrm{d}N_\mathrm{ch}/\mathrm{d}y}\xspace}
\newcommand{\dndeta}       {\ensuremath{\mathrm{d}N_\mathrm{ch}/\mathrm{d}\eta}\xspace}
\newcommand{\avdndeta}     {\ensuremath{\langle\dndeta\rangle}\xspace}
\newcommand{\dNdy}         {\ensuremath{\mathrm{d}N_\mathrm{ch}/\mathrm{d}y}\xspace}
\newcommand{\Npart}        {\ensuremath{N_\mathrm{part}}\xspace}
\newcommand{\Ncoll}        {\ensuremath{N_\mathrm{coll}}\xspace}
\newcommand{\dEdx}         {\ensuremath{\textrm{d}E/\textrm{d}x}\xspace}
\newcommand{\RpPb}         {\ensuremath{R_{\rm pPb}}\xspace}

\newcommand{\nineH}           {$\sqrt{s}~=~0.9$~Te\kern-.1emV\xspace}
\newcommand{\seven}           {$\sqrt{s}~=~7$~Te\kern-.1emV\xspace}
\newcommand{\eight}            {$\sqrt{s}~=~8$~Te\kern-.1emV\xspace}
\newcommand{\thirteen}        {$\sqrt{s}~=~13$~Te\kern-.1emV\xspace}
\newcommand{\thirteensix}    {$\sqrt{s}~=~13.6$~Te\kern-.1emV\xspace}
\newcommand{\fourteen}        {$\sqrt{s}~=~14$~Te\kern-.1emV\xspace}
\newcommand{\twoH}            {$\sqrt{s}~=~0.2$~Te\kern-.1emV\xspace}
\newcommand{\twosevensix}  {$\sqrt{s}~=~2.76$~Te\kern-.1emV\xspace}
\newcommand{\five}               {$\sqrt{s}~=~5.02$~Te\kern-.1emV\xspace}
\newcommand{\fivethirtysix}   {$\sqrt{s}~=~5.36$~Te\kern-.1emV\xspace}
\newcommand{\fivefive}         {$\sqrt{s}~=~5.5$~Te\kern-.1emV\xspace}
\newcommand{\twosevensixnn}{$\sqrt{s_{\mathrm{NN}}}~=~2.76$~Te\kern-.1emV\xspace}
\newcommand{\fivenn}           {$\sqrt{s_{\mathrm{NN}}}~=~5.02$~Te\kern-.1emV\xspace}
\newcommand{\fivethirtysixnn}   {$\sqrt{s_{\mathrm{NN}}}~=~5.36$~Te\kern-.1emV\xspace}
\newcommand{\fivefivenn}         {$\sqrt{s_{\mathrm{NN}}}~=~5.5$~Te\kern-.1emV\xspace}
\newcommand{\LT}           {L{\'e}vy-Tsallis\xspace}
\newcommand{\GeVc}         {Ge\kern-.1emV/$c$\xspace}
\newcommand{\MeVc}         {Me\kern-.1emV/$c$\xspace}
\newcommand{\TeV}          {Te\kern-.1emV\xspace}
\newcommand{\GeV}          {Ge\kern-.1emV\xspace}
\newcommand{\MeV}          {Me\kern-.1emV\xspace}
\newcommand{\tev}          {Te\kern-.1emV\xspace}
\newcommand{\gev}          {\rm Ge\kern-.1emV\xspace}
\newcommand{\mev}          {\rm Me\kern-.1emV\xspace}
\newcommand{\GeVmass}      {Ge\kern-.2emV/$c^2$\xspace}
\newcommand{\MeVmass}      {Me\kern-.2emV/$c^2$\xspace}
\newcommand{\lumi}         {\ensuremath{\mathcal{L}}\xspace}

\newcommand{\ITS}          {\rm{ITS}\xspace}
\newcommand{\TOF}          {\rm{TOF}\xspace}
\newcommand{\ZDC}          {\rm{ZDC}\xspace}
\newcommand{\ZDCs}         {\rm{ZDCs}\xspace}
\newcommand{\ZNA}          {\rm{ZNA}\xspace}
\newcommand{\ZNC}          {\rm{ZNC}\xspace}
\newcommand{\SPD}          {\rm{SPD}\xspace}
\newcommand{\SDD}          {\rm{SDD}\xspace}
\newcommand{\SSD}          {\rm{SSD}\xspace}
\newcommand{\TPC}          {\rm{TPC}\xspace}
\newcommand{\TRD}          {\rm{TRD}\xspace}
\newcommand{\VZERO}        {\rm{V0}\xspace}
\newcommand{\VZEROA}       {\rm{V0A}\xspace}
\newcommand{\VZEROC}       {\rm{V0C}\xspace}
\newcommand{\Vdecay} 	   {\ensuremath{V^{0}}\xspace}

\newcommand{\ee}           {\ensuremath{e^{+}e^{-}}} 
\newcommand{\pip}          {\ensuremath{\pi^{+}}\xspace}
\newcommand{\pim}          {\ensuremath{\pi^{-}}\xspace}
\newcommand{\kap}          {\ensuremath{\rm{K}^{+}}\xspace}
\newcommand{\kam}          {\ensuremath{\rm{K}^{-}}\xspace}
\newcommand{\pbar}         {\ensuremath{\rm\overline{p}}\xspace}
\newcommand{\kzero}        {\ensuremath{{\rm K}^{0}_{\rm{S}}}\xspace}
\newcommand{\lmb}          {\ensuremath{\Lambda}\xspace}
\newcommand{\almb}         {\ensuremath{\overline{\Lambda}}\xspace}
\newcommand{\Om}           {\ensuremath{\Omega^-}\xspace}
\newcommand{\Mo}           {\ensuremath{\overline{\Omega}^+}\xspace}
\newcommand{\X}            {\ensuremath{\Xi^-}\xspace}
\newcommand{\Ix}           {\ensuremath{\overline{\Xi}^+}\xspace}
\newcommand{\Xis}          {\ensuremath{\Xi^{\pm}}\xspace}
\newcommand{\Oms}          {\ensuremath{\Omega^{\pm}}\xspace}
\newcommand{\degree}       {\ensuremath{^{\rm o}}\xspace}
\newcommand{\Dzero}     {\ensuremath{\rm D}^{0}\xspace}
\newcommand{\Dplus}     {\ensuremath{\rm D}^{+}\xspace}
\newcommand{\Dstar}     {\ensuremath{\rm D}^{*+}\xspace}
\newcommand{\Dstarwide} {\ensuremath{\rm D}^{*}(2010)^{+}\xspace}
\newcommand{\Lc}        {\ensuremath{\rm \Lambda}_{\rm c}^{+}\xspace}
\newcommand{\Sc}        {\ensuremath{\rm \Sigma}_{\rm c}^{0,++}\xspace}

%% file: fa_2026-11-17_Opt_C.tex

The ALICE Collaboration would like to thank all its engineers and technicians for their invaluable contributions to the construction of the experiment and the CERN accelerator teams for the outstanding performance of the LHC complex.
The ALICE Collaboration gratefully acknowledges the resources and support provided by all Grid centres and the Worldwide LHC Computing Grid (WLCG) collaboration.
The ALICE Collaboration acknowledges the following funding agencies for their support in building and running the ALICE detector:
A. I. Alikhanyan National Science Laboratory (Yerevan Physics Institute) Foundation (ANSL), State Committee of Science and World Federation of Scientists (WFS), Armenia;
Austrian Academy of Sciences, Austrian Science Fund (FWF): [M 2467-N36] and Nationalstiftung f\"{u}r Forschung, Technologie und Entwicklung, Austria;
Ministry of Communications and High Technologies, National Nuclear Research Center, Azerbaijan;
Rede Nacional de Física de Altas Energias (Renafae), Financiadora de Estudos e Projetos (Finep), Funda\c{c}\~{a}o de Amparo \`{a} Pesquisa do Estado de S\~{a}o Paulo (FAPESP) and The Sao Paulo Research Foundation  (FAPESP), Brazil;
Bulgarian Ministry of Education and Science, within the National Roadmap for Research Infrastructures 2020-2027 (object CERN), Bulgaria;
Ministry of Education of China (MOEC) , Ministry of Science \& Technology of China (MSTC) and National Natural Science Foundation of China (NSFC), China;
Ministry of Science and Education and Croatian Science Foundation, Croatia;
Centro de Aplicaciones Tecnol\'{o}gicas y Desarrollo Nuclear (CEADEN), Cubaenerg\'{\i}a, Cuba;
Ministry of Education, Youth and Sports of the Czech Republic, Czech Republic;
The Danish Council for Independent Research | Natural Sciences, the VILLUM FONDEN and Danish National Research Foundation (DNRF), Denmark;
Helsinki Institute of Physics (HIP), Finland;
Commissariat \`{a} l'Energie Atomique (CEA) and Institut National de Physique Nucl\'{e}aire et de Physique des Particules (IN2P3) and Centre National de la Recherche Scientifique (CNRS), France;
Bundesministerium f\"{u}r Forschung, Technologie und Raumfahrt (BMFTR) and GSI Helmholtzzentrum f\"{u}r Schwerionenforschung GmbH, Germany;
National Research, Development and Innovation Office, Hungary;
Department of Atomic Energy Government of India (DAE), Department of Science and Technology, Government of India (DST), University Grants Commission, Government of India (UGC) and Council of Scientific and Industrial Research (CSIR), India;
National Research and Innovation Agency - BRIN, Indonesia;
Istituto Nazionale di Fisica Nucleare (INFN), Italy;
Japanese Ministry of Education, Culture, Sports, Science and Technology (MEXT) and Japan Society for the Promotion of Science (JSPS) KAKENHI, Japan;
Consejo Nacional de Ciencia (CONACYT) y Tecnolog\'{i}a, through Fondo de Cooperaci\'{o}n Internacional en Ciencia y Tecnolog\'{i}a (FONCICYT) and Direcci\'{o}n General de Asuntos del Personal Academico (DGAPA), Mexico;
Nederlandse Organisatie voor Wetenschappelijk Onderzoek (NWO), Netherlands;
The Research Council of Norway, Norway;
Pontificia Universidad Cat\'{o}lica del Per\'{u}, Peru;
Ministry of Science and Higher Education, National Science Centre and WUT ID-UB, Poland;
Korea Institute of Science and Technology Information and National Research Foundation of Korea (NRF), Republic of Korea;
Ministry of Education and Scientific Research, Institute of Atomic Physics, Ministry of Research and Innovation and Institute of Atomic Physics and Universitatea Nationala de Stiinta si Tehnologie Politehnica Bucuresti, Romania;
Ministerstvo skolstva, vyskumu, vyvoja a mladeze SR, Slovakia;
National Research Foundation of South Africa, South Africa;
Swedish Research Council (VR) and Knut \& Alice Wallenberg Foundation (KAW), Sweden;
European Organization for Nuclear Research, Switzerland;
Suranaree University of Technology (SUT), National Science and Technology Development Agency (NSTDA) and National Science, Research and Innovation Fund (NSRF via PMU-B B05F650021), Thailand;
Turkish Energy, Nuclear and Mineral Research Agency (TENMAK), Turkey;
National Academy of  Sciences of Ukraine, Ukraine;
Science and Technology Facilities Council (STFC), United Kingdom;
National Science Foundation of the United States of America (NSF) and United States Department of Energy, Office of Nuclear Physics (DOE NP), United States of America.
In addition, individual groups or members have received support from:
Czech Science Foundation (grant no. 23-07499S), Czech Republic;
FORTE project, reg.\ no.\ CZ.02.01.01/00/22\_008/0004632, Czech Republic, co-funded by the European Union, Czech Republic;
European Research Council (grant no. 101220549), European Union;
Deutsche Forschungs Gemeinschaft (DFG, German Research Foundation) ``Neutrinos and Dark Matter in Astro- and Particle Physics'' (grant no. SFB 1258), Germany;
CONVECS project, CUP C97H23001700002 FESR 2021-2027 program, Italy.

%% file: appendix.tex
\section{Supplementary material}\label{appendix:supp_mat}

\subsection{Normalized second and third-order antiproton cumulants}

\begin{figure}[htb]
    \centering
    \begin{tabular}{cc}
        \includegraphics[width=0.47\textwidth]{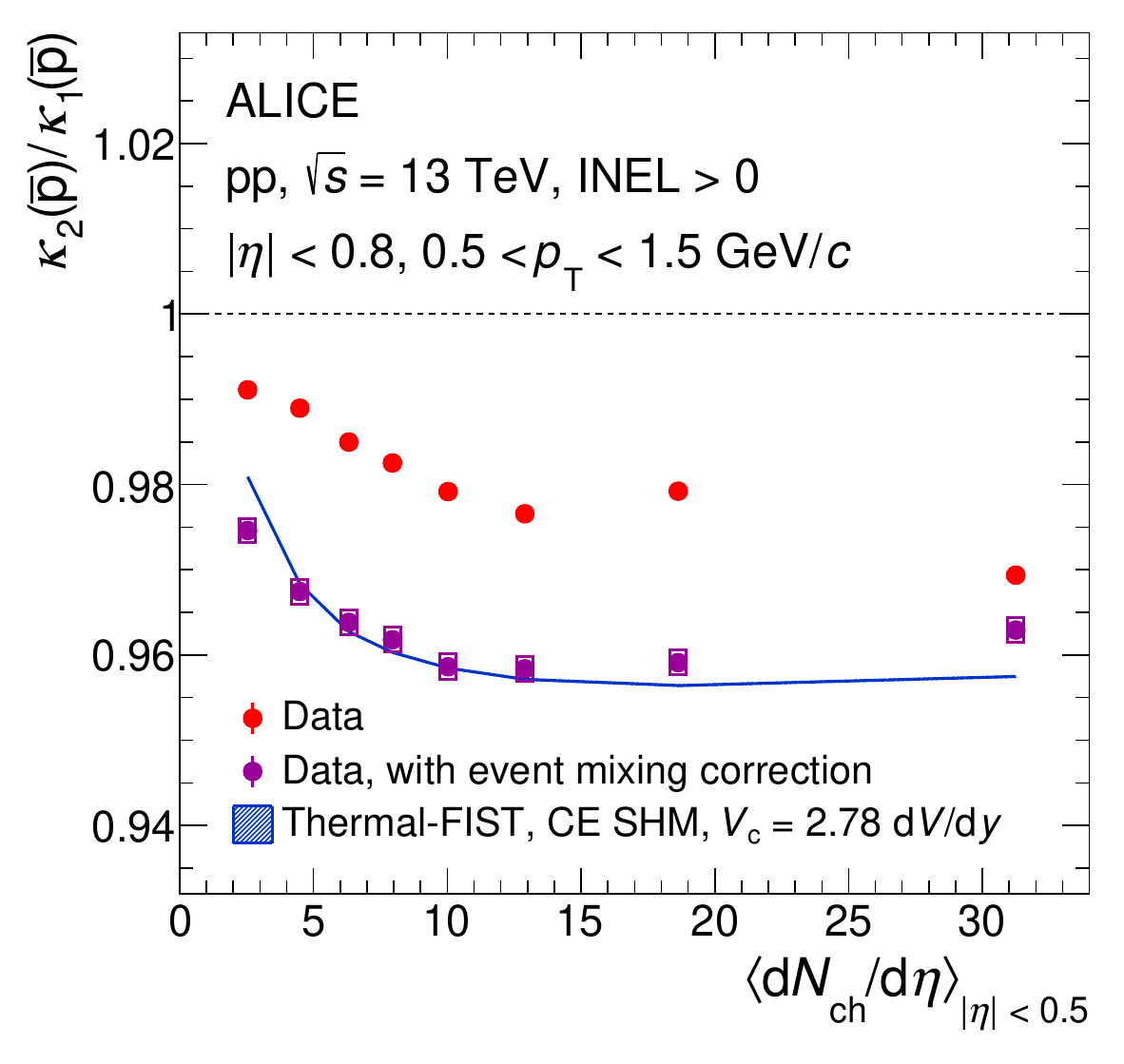} &
        \includegraphics[width=0.47\textwidth]{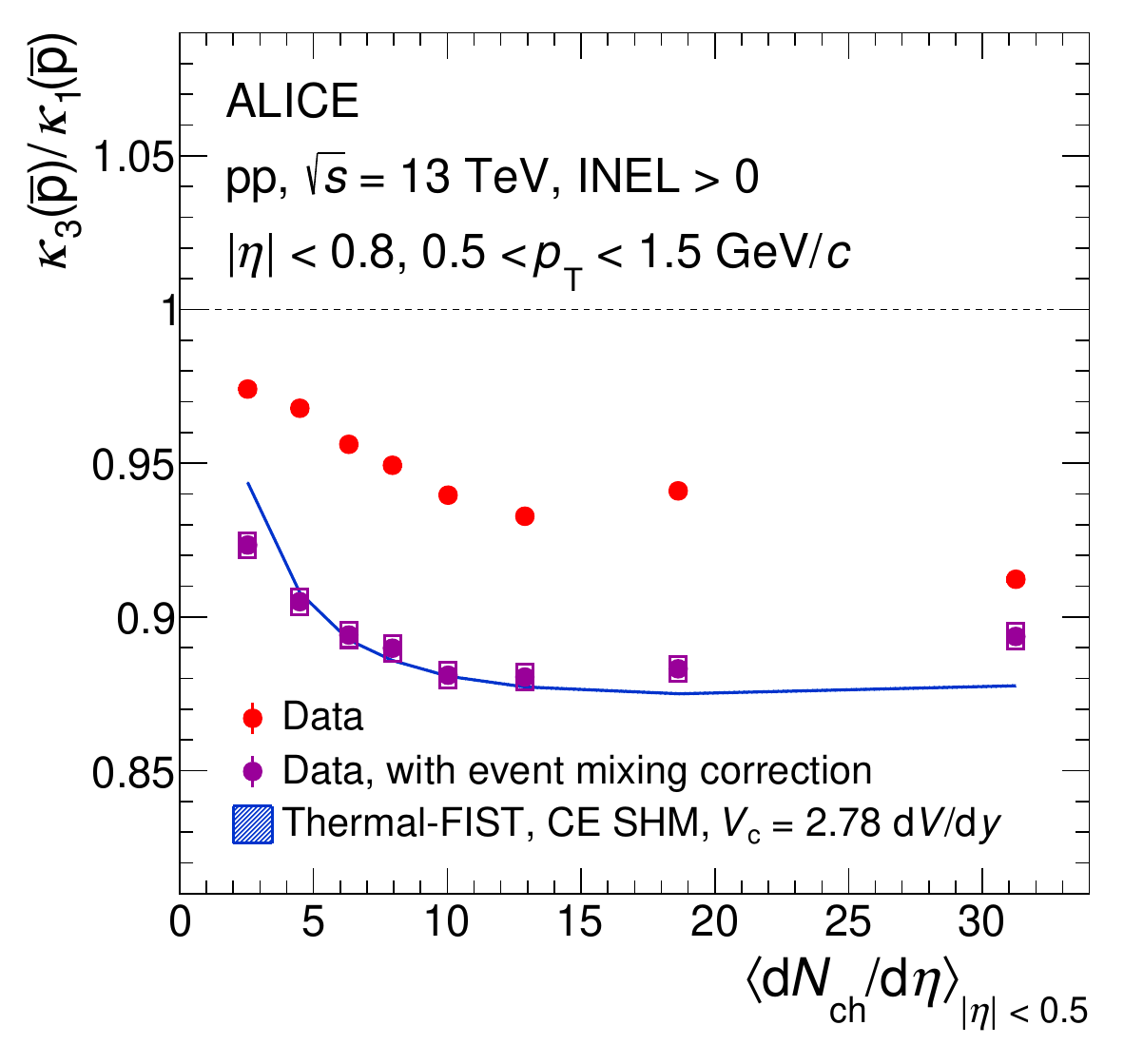} \\
        (a) & (b)
    \end{tabular}
    \caption{Normalized second (a) and third-order (b) cumulants of the antiproton number as a function of the average charged-particle multiplicity at midrapidity, \avdndeta. The highest-multiplicity points were obtained from the HM-triggered sample, while all others were extracted from the MB sample. The data are reported both as uncorrected and corrected for volume fluctuations using the event-mixing technique described in the main text. Statistical and systematic uncertainties are shown as bars and boxes, respectively. The uncorrelated particle production baseline is shown as a black dashed line. The data are compared with calculations from the Thermal-FIST canonical ensemble statistical hadronization model (CE SHM) with a canonical volume $V_{c} = 2.78\ \mathrm{d}V/\mathrm{d}y$. Such calculations are reported at fixed volume.}

    \label{fig:antiproton_cumulants}
\end{figure}

The normalized second and third-order cumulants of the antiproton number are shown in \cref{fig:antiproton_cumulants}. The results are shown both with and without the VF corrections computed using the event-mixing technique. The corrected data points are compared with Thermal-FIST calculations. The thermal parameters of the model were obtained in previous phenomenological works~\cite{Vovchenko:2019kes}. The antiproton $p_{\mathrm{T}}$ spectra were parametrized using Blast-Wave functions. The Blast-Wave parameters were extracted in Ref.~\cite{ALICE:2020nkc}.

%% file: Alice_Authorlist_2026-11-17_Opt_C.tex
\begin{flushleft} 
\small

D.A.H.~Abdallah\,\orcidlink{0000-0003-4768-2718}\,$^{\rm 133}$, 
M.M.~Abedin$^{\rm 4}$, 
I.J.~Abualrob\,\orcidlink{0009-0005-3519-5631}\,$^{\rm 110}$, 
S.~Acharya\,\orcidlink{0000-0002-9213-5329}\,$^{\rm 49}$, 
A.B.~Adiguzel$^{\rm 90}$, 
K.~Agarwal\,\orcidlink{0000-0001-5781-3393}\,$^{\rm II,}$$^{\rm 23}$, 
G.~Aglieri Rinella\,\orcidlink{0000-0002-9611-3696}\,$^{\rm 32}$, 
L.~Aglietta\,\orcidlink{0009-0003-0763-6802}\,$^{\rm 24}$, 
N.~Agrawal\,\orcidlink{0000-0003-0348-9836}\,$^{\rm 25}$, 
Z.~Ahammed\,\orcidlink{0000-0001-5241-7412}\,$^{\rm 131}$
% ...

\section*{Affiliation Notes}

$^{\rm I}$ Deceased\\
$^{\rm II}$ Also at: INFN Trieste, Trieste, Italy\\
$^{\rm III}$ Also at: Fondazione Bruno Kessler (FBK), Trento, Italy\\
$^{\rm IV}$ Also at: Czech Technical University in Prague, Prague, Czech Republic\\
$^{\rm V}$ Also at: Dipartimento DET del Politecnico di Torino, Turin, Italy\\
$^{\rm VI}$ Also at: Universita' e Scuola Normale Superiore, Pisa, Italy
 \\
$^{\rm VII}$ Also at: University College of Dublin, Dublin, Ireland\\
$^{\rm VIII}$ Also at: Department of Applied Physics, Aligarh Muslim University, Aligarh, India\\
$^{\rm IX}$ Also at: Institute of Theoretical Physics, University of Wroclaw, Wroclaw, Poland\\
$^{\rm X}$ Also at: Facultad de Ciencias, Universidad Nacional Aut\'{o}noma de M\'{e}xico, Mexico City, Mexico\\
$^{\rm XI}$ Also at: Lovely Professional University, Punjab, India
\\

\section*{Collaboration Institutes}

$^{1}$ A.I. Alikhanyan National Science Laboratory (Yerevan Physics Institute) Foundation, Yerevan, Armenia\\
$^{2}$ AGH University of Krakow, Cracow, Poland\\
$^{3}$ Bogolyubov Institute for Theoretical Physics, National Academy of Sciences of Ukraine, Kyiv, Ukraine\\
$^{4}$ Bose Institute, Department of Physics  and Centre for Astroparticle Physics and Space Science (CAPSS), Kolkata, India\\
$^{5}$ California Polytechnic State University, San Luis Obispo, California, United States\\
$^{6}$ Central China Normal University, Wuhan, China\\
$^{7}$ Centro de Aplicaciones Tecnol\'{o}gicas y Desarrollo Nuclear (CEADEN), Havana, Cuba\\
$^{8}$ Centro de Investigaci\'{o}n y de Estudios Avanzados (CINVESTAV), Mexico City and M\'{e}rida, Mexico\\
$^{9}$ Chicago State University, Chicago, Illinois, United States\\
$^{10}$ China Nuclear Data Center, China Institute of Atomic Energy, Beijing, China\\
$^{11}$ China University of Geosciences, Wuhan, China\\
$^{12}$ Chungbuk National University, Cheongju, Republic of Korea\\
$^{13}$ Comenius University Bratislava, Faculty of Mathematics, Physics and Informatics, Bratislava, Slovak Republic\\
$^{14}$ Creighton University, Omaha, Nebraska, United States\\
$^{15}$ Department of Physics, Aligarh Muslim University, Aligarh, India\\
$^{16}$ Department of Physics, Pusan National University, Pusan, Republic of Korea\\
$^{17}$ Department of Physics, Sejong University, Seoul, Republic of Korea\\
$^{18}$ Department of Physics, University of California, Berkeley, California, United States\\
$^{19}$ Department of Physics, University of Oslo, Oslo, Norway\\
$^{20}$ Department of Physics and Technology, University of Bergen, Bergen, Norway\\
$^{21}$ Dipartimento di Fisica, Universit\`{a} di Pavia, Pavia, Italy\\
$^{22}$ Dipartimento di Fisica dell'Universit\`{a} and Sezione INFN, Cagliari, Italy\\
$^{23}$ Dipartimento di Fisica dell'Universit\`{a} and Sezione INFN, Trieste, Italy\\
$^{24}$ Dipartimento di Fisica dell'Universit\`{a} and Sezione INFN, Turin, Italy\\
$^{25}$ Dipartimento di Fisica e Astronomia dell'Universit\`{a} and Sezione INFN, Bologna, Italy\\
$^{26}$ Dipartimento di Fisica e Astronomia dell'Universit\`{a} and Sezione INFN, Catania, Italy\\
$^{27}$ Dipartimento di Fisica e Astronomia dell'Universit\`{a} and Sezione INFN, Padova, Italy\\
$^{28}$ Dipartimento di Fisica `E.R.~Caianiello' dell'Universit\`{a} and Gruppo Collegato INFN, Salerno, Italy\\
$^{29}$ Dipartimento DISAT del Politecnico and Sezione INFN, Turin, Italy\\
$^{30}$ Dipartimento di Scienze MIFT, Universit\`{a} di Messina, Messina, Italy\\
$^{31}$ Dipartimento Interateneo di Fisica `M.~Merlin' and Sezione INFN, Bari, Italy\\
$^{32}$ European Organization for Nuclear Research (CERN), Geneva, Switzerland\\
$^{33}$ Faculty of Electrical Engineering, Mechanical Engineering and Naval Architecture, University of Split, Split, Croatia\\
$^{34}$ Faculty of Nuclear Sciences and Physical Engineering, Czech Technical University in Prague, Prague, Czech Republic\\
$^{35}$ Faculty of Physics, Sofia University, Sofia, Bulgaria\\
$^{36}$ Faculty of Science, P.J.~\v{S}af\'{a}rik University, Ko\v{s}ice, Slovak Republic\\
$^{37}$ Faculty of Technology, Environmental and Social Sciences, Bergen, Norway\\
$^{38}$ Frankfurt Institute for Advanced Studies, Johann Wolfgang Goethe-Universit\"{a}t Frankfurt, Frankfurt, Germany\\
$^{39}$ Fudan University, Shanghai, China\\
$^{40}$ Gauhati University, Department of Physics, Guwahati, India\\
$^{41}$ Helmholtz-Institut f\"{u}r Strahlen- und Kernphysik, Rheinische Friedrich-Wilhelms-Universit\"{a}t Bonn, Bonn, Germany\\
$^{42}$ Helsinki Institute of Physics (HIP), Helsinki, Finland\\
$^{43}$ High Energy Physics Group,  Universidad Aut\'{o}noma de Puebla, Puebla, Mexico\\
$^{44}$ Horia Hulubei National Institute of Physics and Nuclear Engineering, Bucharest, Romania\\
$^{45}$ HUN-REN Wigner Research Centre for Physics, Budapest, Hungary\\
$^{46}$ Indian Institute of Technology Bombay (IIT), Mumbai, India\\
$^{47}$ Indian Institute of Technology Indore, Indore, India\\
$^{48}$ INFN, Laboratori Nazionali di Frascati, Frascati, Italy\\
$^{49}$ INFN, Sezione di Bari, Bari, Italy\\
$^{50}$ INFN, Sezione di Bologna, Bologna, Italy\\
$^{51}$ INFN, Sezione di Cagliari, Cagliari, Italy\\
$^{52}$ INFN, Sezione di Catania, Catania, Italy\\
$^{53}$ INFN, Sezione di Padova, Padova, Italy\\
$^{54}$ INFN, Sezione di Pavia, Pavia, Italy\\
$^{55}$ INFN, Sezione di Torino, Turin, Italy\\
$^{56}$ INFN, Sezione di Trieste, Trieste, Italy\\
$^{57}$ Inha University, Incheon, Republic of Korea\\
$^{58}$ Institute for Gravitational and Subatomic Physics (GRASP), Utrecht University/Nikhef, Utrecht, Netherlands\\
$^{59}$ Institute of Experimental Physics, Slovak Academy of Sciences, Ko\v{s}ice, Slovak Republic\\
$^{60}$ Institute of Physics of the Czech Academy of Sciences, Prague, Czech Republic\\
$^{61}$ Institute of Space Science (ISS), Bucharest, Romania\\
$^{62}$ Institut f\"{u}r Kernphysik, Johann Wolfgang Goethe-Universit\"{a}t Frankfurt, Frankfurt, Germany\\
$^{63}$ Instituto de Ciencias Nucleares, Universidad Nacional Aut\'{o}noma de M\'{e}xico, Mexico City, Mexico\\
$^{64}$ Instituto de F\'{i}sica, Universidade Federal do Rio Grande do Sul (UFRGS), Porto Alegre, Brazil\\
$^{65}$ Instituto de F\'{\i}sica, Universidad Nacional Aut\'{o}noma de M\'{e}xico, Mexico City, Mexico\\
$^{66}$ iThemba LABS, National Research Foundation, Somerset West, South Africa\\
$^{67}$ Jeonbuk National University, Jeonju, Republic of Korea\\
$^{68}$ Korea Institute of Science and Technology Information, Daejeon, Republic of Korea\\
$^{69}$ Laboratoire de Physique Subatomique et de Cosmologie, Universit\'{e} Grenoble-Alpes, CNRS-IN2P3, Grenoble, France\\
$^{70}$ Lawrence Berkeley National Laboratory, Berkeley, California, United States\\
$^{71}$ Lund University Department of Physics, Division of Particle Physics, Lund, Sweden\\
$^{72}$ Marietta Blau Institute, Vienna, Austria\\
$^{73}$ Nagasaki Institute of Applied Science, Nagasaki, Japan\\
$^{74}$ Nara Women{'}s University (NWU), Nara, Japan\\
$^{75}$ National Centre for Nuclear Research, Warsaw, Poland\\
$^{76}$ National Institute of Science Education and Research, Homi Bhabha National Institute, Jatni, India\\
$^{77}$ National Nuclear Research Center, Baku, Azerbaijan\\
$^{78}$ National Research and Innovation Agency - BRIN, Jakarta, Indonesia\\
$^{79}$ Niels Bohr Institute, University of Copenhagen, Copenhagen, Denmark\\
$^{80}$ Nikhef, National institute for subatomic physics, Amsterdam, Netherlands\\
$^{81}$ Nuclear Physics Group, STFC Daresbury Laboratory, Daresbury, United Kingdom\\
$^{82}$ Nuclear Physics Institute of the Czech Academy of Sciences, Husinec-\v{R}e\v{z}, Czech Republic\\
$^{83}$ Oak Ridge National Laboratory, Oak Ridge, Tennessee, United States\\
$^{84}$ Ohio State University, Columbus, Ohio, United States\\
$^{85}$ Physics Department, Panjab University, Chandigarh, India\\
$^{86}$ Physics Department, University of Jammu, Jammu, India\\
$^{87}$ Physics Program and International Institute for Sustainability with Knotted Chiral Meta Matter (WPI-SKCM$^{2}$), Hiroshima University, Hiroshima, Japan\\
$^{88}$ Physikalisches Institut, Eberhard-Karls-Universit\"{a}t T\"{u}bingen, T\"{u}bingen, Germany\\
$^{89}$ Physikalisches Institut, Ruprecht-Karls-Universit\"{a}t Heidelberg, Heidelberg, Germany\\
$^{90}$ Physik Department, Technische Universit\"{a}t M\"{u}nchen, Munich, Germany\\
$^{91}$ Politecnico di Bari and Sezione INFN, Bari, Italy\\
$^{92}$ Research Division and ExtreMe Matter Institute EMMI, GSI Helmholtzzentrum f\"ur Schwerionenforschung GmbH, Darmstadt, Germany\\
$^{93}$ Saga University, Saga, Japan\\
$^{94}$ Saha Institute of Nuclear Physics, Homi Bhabha National Institute, Kolkata, India\\
$^{95}$ School of Physics and Astronomy, University of Birmingham, Birmingham, United Kingdom\\
$^{96}$ Secci\'{o}n F\'{\i}sica, Departamento de Ciencias, Pontificia Universidad Cat\'{o}lica del Per\'{u}, Lima, Peru\\
$^{97}$ SUBATECH, IMT Atlantique, Nantes Universit\'{e}, CNRS-IN2P3, Nantes, France\\
$^{98}$ Sungkyunkwan University, Suwon City, Republic of Korea\\
$^{99}$ Suranaree University of Technology, Nakhon Ratchasima, Thailand\\
$^{100}$ Technical University of Ko\v{s}ice, Ko\v{s}ice, Slovak Republic\\
$^{101}$ The Henryk Niewodniczanski Institute of Nuclear Physics, Polish Academy of Sciences, Cracow, Poland\\
$^{102}$ The University of Texas at Austin, Austin, Texas, United States\\
$^{103}$ Universidad Aut\'{o}noma de Sinaloa, Culiac\'{a}n, Mexico\\
$^{104}$ Universidade de S\~{a}o Paulo (USP), S\~{a}o Paulo, Brazil\\
$^{105}$ Universidade Estadual de Campinas (UNICAMP), Campinas, Brazil\\
$^{106}$ Universidade Federal do ABC, Santo Andre, Brazil\\
$^{107}$ Universitatea Nationala de Stiinta si Tehnologie Politehnica Bucuresti, Bucharest, Romania\\
$^{108}$ University of Cape Town, Cape Town, South Africa\\
$^{109}$ University of Derby, Derby, United Kingdom\\
$^{110}$ University of Houston, Houston, Texas, United States\\
$^{111}$ University of Jyv\"{a}skyl\"{a}, Jyv\"{a}skyl\"{a}, Finland\\
$^{112}$ University of Kansas, Lawrence, Kansas, United States\\
$^{113}$ University of Liverpool, Liverpool, United Kingdom\\
$^{114}$ University of Science and Technology of China, Hefei, China\\
$^{115}$ University of Silesia in Katowice, Katowice, Poland\\
$^{116}$ University of South-Eastern Norway, Kongsberg, Norway\\
$^{117}$ University of Tennessee, Knoxville, Tennessee, United States\\
$^{118}$ University of the Witwatersrand, Johannesburg, South Africa\\
$^{119}$ University of Tokyo, Tokyo, Japan\\
$^{120}$ University of Tsukuba, Tsukuba, Japan\\
$^{121}$ University of Zagreb Faculty of Science, Department of Physics, Zagreb, Croatia\\
$^{122}$ Universit\"{a}t M\"{u}nster, Institut f\"{u}r Kernphysik, M\"{u}nster, Germany\\
$^{123}$ Universit\'{e} Clermont Auvergne, CNRS/IN2P3, LPC, Clermont-Ferrand, France\\
$^{124}$ Universit\'{e} de Lyon, CNRS/IN2P3, Institut de Physique des 2 Infinis de Lyon, Lyon, France\\
$^{125}$ Universit\'{e} de Strasbourg, CNRS, IPHC UMR 7178, F-67000 Strasbourg, France, Strasbourg, France\\
$^{126}$ Universit\'{e} Paris-Saclay, Centre d'Etudes de Saclay (CEA), IRFU, D\'{e}partment de Physique Nucl\'{e}aire (DPhN), Saclay, France\\
$^{127}$ Universit\'{e}  Paris-Saclay, CNRS/IN2P3, IJCLab, Orsay, France\\
$^{128}$ Universit\`{a} degli Studi di Foggia, Foggia, Italy\\
$^{129}$ Universit\`{a} del Piemonte Orientale, Vercelli, Italy\\
$^{130}$ Universit\`{a} di Brescia, Brescia, Italy\\
$^{131}$ Variable Energy Cyclotron Centre, Homi Bhabha National Institute, Kolkata, India\\
$^{132}$ Warsaw University of Technology, Warsaw, Poland\\
$^{133}$ Wayne State University, Detroit, Michigan, United States\\
$^{134}$ Yale University, New Haven, Connecticut, United States\\
$^{135}$ Yildiz Technical University, Istanbul, Turkey\\
$^{136}$ Yonsei University, Seoul, Republic of Korea\\
$^{137}$ Affiliated with an institute formerly covered by a cooperation agreement with CERN\\
$^{138}$ Affiliated with an international laboratory covered by a cooperation agreement with CERN.\\

\end{flushleft} 